\documentclass[prx,twocolumn,longbibliography,superscriptaddress,preprintnumbers]{revtex4-2}
\usepackage[colorlinks,bookmarks=true,citecolor=blue,linkcolor=blue,urlcolor=blue]{hyperref}
\usepackage{dcolumn,graphicx,amsfonts,amsthm,bm,color,appendix,float,tabularx}
\usepackage{braket}
\usepackage[normalem]{ulem}
\usepackage[version=4]{mhchem}
\usepackage{siunitx}
\usepackage{CJKutf8}
\usepackage{multirow}
\usepackage{booktabs}
\usepackage[dvipsnames]{xcolor}
\usepackage{soul}
\usepackage{graphicx}
\usepackage{subcaption}
\usepackage{braket}
\usepackage[capitalize]{cleveref} 

\usepackage{ragged2e}
\usepackage{orcidlink}

\makeatletter
\renewcommand{\@makecaption}[2]{%
    \par
    \vskip\abovecaptionskip
    \begingroup
    \small
    \justifying
    \noindent #1.\ #2\par
    \endgroup
    \vskip\belowcaptionskip
}
\makeatother

\definecolor{softgreen}{RGB}{90, 150, 90}

\usepackage{changes}

\definechangesauthor[name=OG, color=ForestGreen]{ogrev}

\newcommand{\angs}[1]{$\mathring{\mathrm{A}}$}

\newcommand{\CCQ}{Center for Computational Quantum Physics, Flatiron Institute,New York, NY 10010, USA}

\begin{document}

\title{Capturing many-body electronic correlations in the equations of state of iron at Earth's mantle conditions}

\author{I. Park\,\orcidlink{0000-0003-0161-711X}}
\email{ipark@flatironinstitute.org} 
\affiliation{\CCQ}

\author{J. Jiang}
\affiliation{Department of Physics, Xiamen University, Fujian, 361005, China}

\author{Y. Sun}
\affiliation{Department of Physics, Xiamen University, Fujian, 361005, China}

\author{S. Giuli\,\orcidlink{0009-0004-7341-3655}}
\affiliation{\CCQ}

\author{J.-M. Lihm\,\orcidlink{0000-0003-0900-0405}}
\affiliation{\CCQ}

\author{O.~Gingras\,\orcidlink{0000-0003-3970-6273}}
\email{ogingras@flatironinstitute.org} 
\affiliation{\CCQ}
\affiliation{Université Paris-Saclay, CNRS, CEA, Institut de physique théorique, 91191, Gif-sur-Yvette, France}

\author{R. M. Wentzcovitch}
\email{rmw2150@columbia.edu} 
\affiliation{Department of Applied Physics and Applied Mathematics, Columbia University, New York, NY 10027, USA}
\affiliation{Department of Earth and Environmental Sciences, Columbia University, New York, NY 10027, USA}
\affiliation{Lamont Doherty Earth Observatory, Columbia University, New York, NY 10027, USA}

\date{\today}

\begin{abstract} 
Predicting the equations of state of iron at Earth's mantle conditions is a central unsolved question of first-principles geophysics calculations. While density functional theory (DFT) is successful in reproducing experimental observations at Earth's core conditions, its predictions for the mantle remain unsatisfactory.
The discrepancy is believed to originate from electronic correlation effects that are lacking in DFT, since the localized character of the iron $d$-electrons becomes more important at lower pressures.
In this work, we explored a computationally efficient approach that corrects DFT by capturing most of the missing correlations generated by the iron $d$-electrons: the union of DFT and the Gutzwiller approximation (DFT+GA) at finite temperature.
Combining the electronic free energies obtained from charge-self-consistent DFT+GA with quasi-harmonic phonon contributions, we obtain the equations of state for both the hcp and fcc phases of iron in substantially better agreement with experiments. Electronic correlations also stabilize fcc iron relative to hcp iron and noticeably improve the predicted fcc--hcp transition pressure compared with DFT calculations including phonon contributions, while quantitative differences remain in the temperature dependence of the phase boundary.
These results reinforce the importance of strong electronic correlation effects at planetary interior conditions and establish DFT+GA as a useful computational approach for investigating these systems. 
\end{abstract}

\maketitle


\section{Introduction}
Iron is the principal constituent of rocky planetary cores, of which equation of states (EOS) provides an essential reference for interpreting their densities and elastic properties~\cite{steinle2001elasticity, dewaele2006quasihydrostatic,tsujino2013equation, tateno2010structure}. Its geophysical relevance extends to lower pressures, where iron-rich metallic alloys are present in Earth's mantle~\cite{frost2004experimental, smith2016large, rohrbach2011redox}. From a condensed-matter perspective, iron is also a prototypical transition metal with a partially filled $3d$ electronic shell, in which electronic correlations, lattice vibrations, magnetism, and structural stability are closely connected~\cite{leonov2011electronic, leonov2014electronic, han2018phonon}. Therefore, accurately describing the thermodynamic properties of elemental iron over a broad range of pressures and temperatures is an important problem both in geophysics and condensed matter physics.

Density functional theory (DFT), often combined with phonon calculations, has been used to investigate the thermal EOS of iron~\cite{alfe2001thermodynamics,sha2010first,zhuang2021thermodynamic}. 
Lattice vibrations affect thermal expansion, thermal pressure, and the relative stability of different phases, making their inclusion important in describing finite-temperature thermodynamic properties. For example, for the hexagonal close packed (hcp) structural phase of iron (hcp-Fe) relevant to planetary cores at high-pressure, including vibrational contributions to the DFT free energy reproduces well its compression behavior at extremely high pressures (a few hundred GPa).

At lower pressures, however, discrepancies from the experimental compression curve are amplified, particularly at pressures comparable to those in Earth's mantle below $\sim100$\,GPa~\cite{zhuang2021thermodynamic}.
A natural explanation to this observation is that the partially filled Fe-$3d$ electrons become more localized at lower pressures, therefore exhibiting enhanced fluctuating local moments. Those can modify the electronic binding, its volume dependence, and the electronic free energy. The local moment effects and the entropic contribution are also expected to be more important at higher temperatures. 

An approach that has been successful in capturing such strong electronic correlations is the union of DFT with a many-body method. Dynamical mean-field theory (DMFT)~\cite{georges1992hubbard,georgesRMP1996,kotliarRMP2006} has been a method of choice since it captures exactly local correlations. Previous DFT+DMFT studies have demonstrated the role of correlation effects in EOS and the relative phase stability of iron~\cite{leonov2011electronic,leonov2014electronic, pourovskii2014impact}, which have primarily focused on the body center cubic (bcc)--face center cubic (fcc) transition at ambient pressure or the EOS and bcc--hcp transition at room temperature. However, extending such studies to a systematic description of thermal EOS and phase boundaries requires precise free energy evaluations over a range of volumes and temperatures, which remains numerically challenging within DFT+DMFT, particularly when resolving small free energy differences between competing phases.

To this end, we employ the finite-temperature ghost Gutzwiller approximation (ghost-GA) combined with DFT (DFT+ghost-GA). The recently developed formulation~\cite{GEM, giuli2026unifying} of ghost-GA~\cite{lanata2017emergent, lanata2022operatorial, frank2021quantum, lanata2023derivation} establishes its connection to DMFT and provides direct access to electronic entropy and free energy through a variational functional, without requiring thermodynamic integration. 
The direct access, together with its computational efficiency and controllable convergence to DMFT through as increasing number of auxiliary ``ghost'' orbitals, makes ghost-GA a reliable, useful and efficient method for thermodynamic calculations of materials. These features also offer a promising route to large-scale thermodynamic studies of more complex systems, including iron-rich alloys under planetary interior conditions.

In this work, we use the finite-temperature DFT+ghost-GA approach to investigate the thermal EOS and the relative phase stability of hcp-Fe and fcc-Fe at lower pressures. 
We use the conventional GA limit ($B=1$, where $B$ denotes the number of auxiliary ghost orbitals per physical orbital) within a charge-self-consistent (CSC) scheme, hereafter referred to as CSC DFT+GA. 
Vibrational contributions to the free energy are also included within the quasi-harmonic approximation.
At room temperature, electronic correlations provide dominant corrections to the DFT, increasing the equilibrium volumes and reducing the excessive stiffness, bringing the EOS of hcp-Fe into substantially better agreement with experiments. 
At higher temperatures, phonon contributions to the free energy become increasingly important alongside electronic correlation effects, particularly in describing thermal expansion and thermal softening. Therefore, accounting for both electronic correlations and phonon contributions is needed to quantitatively reproduce EOS and the pressure-induced fcc--hcp phase transition. Our work highlights CSC DFT+GA as a computationally efficient approach to the thermodynamics of correlated materials.


\section{Methods}

\subsection{DFT}
Density functional theory (DFT) calculations were performed using \texttt{Quantum ESPRESSO}~\cite{QE} software package.  The Perdew-Burke-Ernzerhof (PBE) exchange-correlation functional~\cite{PBE} and the Garrity-Bennett-Rabe-Vanderbilt (GBRV) ultrasoft pseudopotentials~\cite{GBRV} were used. The Fe $3s$ and $3p$ semicore states were included in the valence, and a kinetic energy cutoff of 120~Ry for wavefunctions and 1200~Ry for charge density were set. The initial DFT self-consistent calculations used a $\Gamma$-centered $11\times 11\times 11$ $\mathbf{k}$-point mesh for fcc-Fe and $11\times 11\times 6$ $\mathbf{k}$-point mesh for hcp-Fe. An energy convergence threshold for self-consistency was set to $10^{-8}$~Ry. Fermi-Dirac broadening with a smearing width of $k_{\rm B}T$ was used at each target temperatures.

\subsection{Embedded Hamiltonians construction}
After obtaining Kohn-Sham (KS) states, the Fe $3d$ correlated subspace was constructed using projected local orbitals. L\"owdin orthogonalized pseudo-atomic $3d$ orbitals projected onto KS states~\cite{qiao2023wannier} in a wide window of 16 (30) bands for fcc (hcp) structure were used to construct projection-only Wannier functions using \texttt{Wannier90}~\cite{w90-pizzi, w90-marzari}.
The semicore $3s$ and $3p$ states were excluded from the projection.
The orthogonal complement of the Wannier subspace defines the uncorrelated basis, denoted by $Q$.
In the resulting $d + Q$ basis, the lattice Hamiltonian is written as:
\begin{equation}
H_{\mathrm{latt}}(\mathbf{k})=
U_\mathbf{k} \varepsilon_\mathbf{k}^\mathrm{KS} U^\dagger_\mathbf{k}=
\begin{pmatrix}
H_{dd}(\mathbf{k}) & H_{dQ}(\mathbf{k})\\
H_{Qd}(\mathbf{k}) & H_{QQ}(\mathbf{k})
\end{pmatrix}.
\end{equation}
Here, $U_{\mathbf{k}}$ is the unitary transformation from the selected KS states to the $d+Q$ basis, and $\varepsilon_{\mathbf{k},\nu\nu'}^\mathrm{KS} = \delta_{\nu\nu'} \varepsilon_{\mathbf{k}\nu}^\mathrm{KS}$ is a diagonal matrix of KS eigenvalues.

For each Fe site $i$, the local $d$-orbital Hamiltonian was defined as $h_{d,i}^{\mathrm{loc}}=\sum_{\mathbf{k}}w_{\mathbf{k}} H_{d_i d_i}(\mathbf{k})$,  where $w_{\mathbf{k}}$ are normalized $\mathbf{k}$-point weights. In case of fcc-Fe, there's only one Fe atom, and hcp-Fe has two Fe atoms in the unit cell, therefore the local the Hamiltonian is defined as $h_d^{\mathrm{loc}}=\bigoplus_i h_{d,i}^{\mathrm{loc}}$. As a result, the lattice and local on-site terms passed to the ghost-GA algorithm (see Sec.~\ref{sec:methods_ghostGA}) are:
\begin{equation}
    \begin{aligned}
    t(\mathbf{k}) &=
    H_{\mathrm{latt}}(\mathbf{k})-
    \begin{pmatrix}
    h_d^{\mathrm{loc}} & 0\\
    0 & 0
    \end{pmatrix},\\
    \epsilon_{d,i} &= h_{d,i}^{\mathrm{loc}}-\Sigma_{\mathrm{DC}}I.
    \end{aligned}
\end{equation}
where $\Sigma_{\mathrm{DC}}$ is the double-counting self-energy defined below and $I$ is the identity matrix.
Note that the on-site terms of the uncorrelated states were retained in $t(\mathbf{k})$.


For the interaction Hamiltonian, the rotationally invariant Kanamori interaction with interaction parameters $U=4.5$\,eV and $J=0.695$\,eV was used. We used the `Held' double-counting scheme~\cite{held2007electronic} with a nominal occupancy of $n_d^0 = 6$ for each Fe atom.
The double-counting potential and energy are therefore given by
\begin{align}
\Sigma_{\mathrm{DC}}
&=\bar{U}\left(n_d^0-\frac{1}{2}\right),\\
E_{\mathrm{DC}}
&=\sum_i\left[
\frac{\bar{U}}{2}n_d^0(n_d^0-1)
+\Sigma_{\mathrm{DC}}(n_{d,i}-n_d^0)
\right],
\end{align}
where $\bar{U}=U-\frac{20}{9}J$ for the five-orbital
Kanamori interaction, and $n_{d,i}$ is the total occupation
of the correlated $d$ shell at site $i$, summed over both spins.

\subsection{Finite-T ghost-GA}
\label{sec:methods_ghostGA}
Electronic correlation effects were treated within the finite-temperature ghost-Gutzwiller approximation (ghost-GA)~\cite{giuli2026unifying}, as implemented in the Ghost Embedding Method package (\texttt{GEM})~\cite{GEM}. Throughout this work, we used $B=1$, \textit{i.e.} one auxiliary ghost orbital for each physical orbital, which corresponds to the conventional Gutzwiller limit of the ghost-GA. In the remainder of this manuscript, we use gGA to refer to the general formalism, ghost-GA, and GA to denote
its $B=1$ limit. The lattice Hamiltonians were constructed as explained in the previous section. The interacting Hamiltonian was solved by exact diagonalization using the \texttt{SimpleED} solver of \texttt{GEM}~\cite{GEM}. The coupled stationary equation for $(R, \Lambda, D, \Lambda^c, \mu)$ ($\mu$ is chemical potential) was solved with the Newton method using a convergence criteria $|g|<10^{-6}$ where $g$ is the gradient of the gGA functional with respect to its parameters.

\subsection{Charge self-consistent DFT+ghost-GA}
CSC DFT+gGA calculations were performed using an in-house charge-update interface based on \texttt{Quantum ESPRESSO} and \texttt{Wannier90}, similarly designed as \texttt{TRIQS/solid\_dmft}~\cite{beck2022}.
The physical one-particle density matrix $N_{\mathbf{k}}^{\mathrm{phys}}$ in the $d+Q$ basis was obtained from \texttt{GEM}~\cite{GEM}.
The occupation correction was calculated as:
\begin{equation}
\begin{aligned}
N_{\mathbf{k}}^{\mathrm{gGA,KS}}
&=U_{\mathbf{k}}^\dagger
N_{\mathbf{k}}^{\mathrm{phys}}U_{\mathbf{k}},\\
\Delta N_{\mathbf{k},\nu\nu'}
&=N_{\mathbf{k},\nu\nu'}^{\mathrm{gGA,KS}}
-f_{\mathbf{k}\nu}^{\mathrm{KS}}\delta_{\nu\nu'} .
\end{aligned}
\end{equation}

Here, $f_{\mathbf{k}\nu}^{\mathrm{KS}}$ are the KS Fermi--Dirac
occupations.
The DFT charge density, as well as the Hartree and exchange-correlation potentials, are updated with this corrected density matrix.
The charge cycle was repeated until the changes in both QE and GEM total energies were below $5\times10^{-4}$~eV/Fe and the change in the chemical potential was ensured to be converged below $10^{-3}$~eV.

The DFT+gGA electronic free energy~\cite{lee2024charge} can be evaluated as: 
\begin{equation}
\begin{aligned}
F_{\mathrm{el}}^{\mathrm{DFT+gGA}}
={}&E_{\mathrm{DFT}}[\rho]
-E_{\mathrm{band}}^{\mathrm{KS}}
+E_{\mathrm{1b}}^{\mathrm{gGA}}\\
&+\langle H_{\mathrm{int}}\rangle
-E_{\mathrm{DC}}-TS_{\mathrm{gGA}}.
\end{aligned}
\label{eq:F_gGA}
\end{equation}
Here, $E_{\mathrm{DFT}}[\rho]$ is the DFT energy contribution evaluated
at the converged charge density $\rho$, with the KS smearing entropy
excluded. The KS band energy and the correlated one-body energy in
the selected band-energy window $\mathcal{W}$ are
\begin{equation}
\begin{aligned}
E_{\mathrm{band}}^{\mathrm{KS}}
&=\sum_{\mathbf{k},\nu\in\mathcal{W},\sigma}
w_{\mathbf{k}}\epsilon_{\mathbf{k}\nu\sigma}^{\mathrm{KS}}
f_{\mathbf{k}\nu\sigma}^{\mathrm{KS}},\\
E_{\mathrm{1b}}^{\mathrm{gGA}}
&=\sum_{\mathbf{k},\sigma}w_{\mathbf{k}}
\operatorname{Tr}_{d+Q}
\!\left[
H_{\mathrm{latt}}^\sigma(\mathbf{k})
N_{\mathbf{k}\sigma}^{\mathrm{phys}}
\right].
\end{aligned}
\end{equation}
$\langle H_{\mathrm{int}}\rangle$ is the sum of the local interaction
energies, $E_{\mathrm{DC}}$ is
the double-counting energy defined above, and $S_{\mathrm{gGA}}$ is
the electronic entropy obtained from \texttt{GEM}~\cite{GEM}.

\subsection{Phonon calculation}
DFT calculations for phonon forces were performed using \texttt{Quantum ESPRESSO}~\cite{QE, QE2017} with the PBE functional~\cite{PBE} and scalar-relativistic projector augmented-wave (PAW) potentials~\cite{blochl1994projector}. Fe $3s^{2}3p^{6}3d^{6}4s^{2}$ states were treated as valence electrons~\cite{dalcorso2014pseudopotentials}. Wave-function and charge-density cutoffs were 100 and 1000~Ry, respectively. Fermi--Dirac smearing was used at an electronic temperature of 300~K, with an SCF convergence threshold of $10^{-6}$~Ry. Supercell force calculations used unshifted $\mathbf{k}$-point meshes with a nominal reciprocal-space spacing of $2\pi \times 0.025$~\angs{}$^{-1}$. Harmonic phonons were calculated using the finite-displacement method in \texttt{Phonopy}~\cite{togo2023implementation, togo2023first}, with displacements of 0.02~Bohr applied to $3\times3\times3$ hcp supercells (54 atoms) and $4\times4\times4$ fcc supercells (64 atoms).

\begin{figure}[hb!]
    \includegraphics[width=0.85\linewidth]{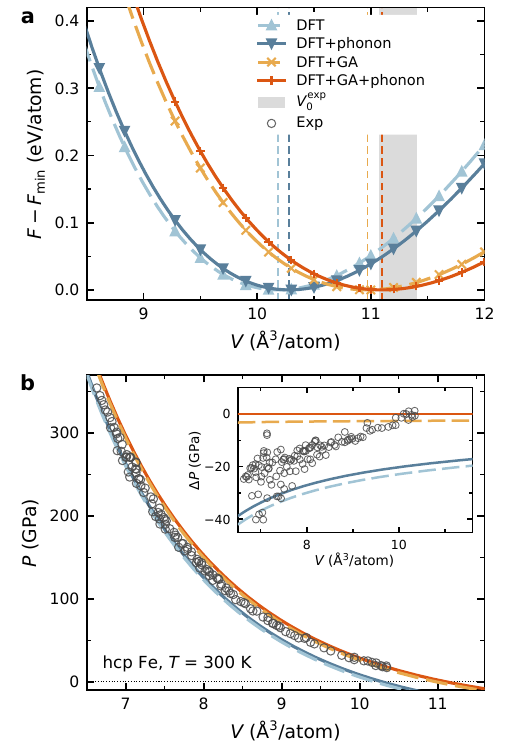}
    \caption{{\bf Helmholtz free energy and compression curve of hcp-Fe at room temperature.} {\bf a.} Helmholtz free energy $F(V)$ relative to its minimum, obtained from DFT (triangle), DFT+phonon (inverted triangle), DFT+GA (cross), and DFT+GA+phonon (plus). Lines are BM3 fits (see main text), and colored dashed vertical lines mark the fitted equilibrium volume $V_0$. The grey box indicates the range of experimental $V_0$ in Table~\ref{tab:hcp_300K}~\cite{yamazaki2012p, dewaele2006quasihydrostatic, fei2016thermal}.
    {\bf b.} Compression curves $P(V)$ obtained from the fits in {\bf a}, compared with experimental data (open circles)~\cite{mao1990static, dubrovinsky2000situ, dewaele2006quasihydrostatic, fei2016thermal, sakai2014equation}. Inset: pressure difference $\Delta P(V) = P_{\rm X}(V) - P_{\rm DFT+GA+phonon}(V)$ where X denotes DFT, DFT+phonon, DFT+GA, or experiments.}
    \label{fig1}
\end{figure}

\begin{table*}[t!]
    \centering
    \caption{
    {\bf Equation-of-state parameters of hcp-Fe at room temperature.} $V_0$, $B_0$, and $B'_0$, and isothermal bulk moduli $B_T (P)$ at $P=20$ GPa. The calculated values are obtained from BM3 fits of $F(V)$ over the computed volume range.
    The experimental values are the 300~K reference parameters of the published thermal equations of states, the BM3- and Vinet-EOSs of Yamazaki et al.~\cite{yamazaki2012p}, Fei et al.~\cite{fei2016thermal}, and Dewaele et al.~\cite{dewaele2006quasihydrostatic}. The data reported by Dewaele et al. and Fei et al. are based on thermal EOS. 
    $B_T(P=20~\mathrm{GPa})$ is evaluated from each EOS. Numbers in parentheses are the uncertainties quoted in each source.
    \vspace{0.5em}
    }
    \label{tab:hcp_300K}
    \small
    \begin{ruledtabular}
    \begin{tabular}{lccccc}
    & \shortstack{$V_0$\\
      (\angs{}$^3$/atom)}
    & \shortstack{$B_0$\\
      (GPa)}
    & \shortstack{$B'_0$\\
      \vphantom{(GPa)}}
    & \shortstack{$B_T(P=20\,\mathrm{GPa})$\\
      (GPa)}
    \\
    \hline
    DFT    & 10.19     & 291        & 4.58     & 380 \\
    DFT+phonon   & 10.28     & 280        & 4.60     & 369 \\
    DFT+GA   & 10.97     & 224        & 4.71     & 314 \\
    DFT+GA+phonon   & 11.10     & 213        & 4.73     & 304 \\
    Exp.   &           &            &          &     \\
    \quad Yamazaki (2012), BM3~\cite{yamazaki2012p}   & 11.08(3)  & 202(7)     & 4.5(2)   & 288 \\
    \quad Yamazaki (2012), Vinet~\cite{yamazaki2012p} & 11.09(3)  & 196(8)     & 4.8(2)   & 286 \\
    \quad Fei (2016), BM3~\cite{fei2016thermal}  & 11.21     & 172.7(1.4) & 4.79(5)  & 264 \\
    \quad Dewaele, Vinet (2006)~\cite{dewaele2006quasihydrostatic}    & 11.21(5)  & 163(8)     & 5.38(16) & 263 \\
    \end{tabular}
    \end{ruledtabular}
\end{table*}

\section{Equation of state of hcp-iron at room temperature}

Figure~\ref{fig1}(a) shows the Helmholtz free energy $F(V)$ of hcp-Fe at $T=300$~K, each curve referenced to its minimum. For each method, the Helmholtz free energy is 
\begin{equation}
  F(V,T) = F_{\mathrm{el}}(V,T) + F_{\mathrm{ph}}(V,T),
  \label{eq:F_total}
\end{equation}
where $F_{\mathrm{el}}$ is either the DFT free energy or the DFT+GA free energy of Eq.~(\ref{eq:F_gGA}), and $F_{\mathrm{ph}}$ is the quasi-harmonic phonon free energy, included only in the ``+phonon'' results.
The $F(V,T)$ values computed at temperature $T$ are fitted to the third-order Birch--Murnaghan (BM3) equation of state~\cite{birch1947finite},
\begin{align}
  F(V) & = F_0 + \tfrac{9 V_0 B_0}{16}
  \Big\{ \big[\eta^{2}-1\big]^{3} B_0'
       + \big[\eta^{2}-1\big]^{2} \big[6-4\eta^{2}\big] \Big\}
  \notag \\
  & \text{with} \quad \eta \equiv \left(\frac{V_0}{V}\right)^{1/3},
  \label{eq:BM3}
\end{align}
with four fitting parameters $\{F_0, V_0, B_0, B_0'\}$ all of which depend on $T$. 
$V_0$ is the equilibrium volume, that is where $F(V)$ has its minimum ($P=0$).
$B_0 = V_0\,(\partial^2 F/\partial V^2)_T\big|_{V_0}$ is the isothermal bulk modulus at zero pressure, and $B_0' = (\partial B_T/\partial P)_T\big|_{P=0}$ is its pressure derivative. 
The compression curve $P(V)$ and the isothermal bulk modulus $B_T(P)$ then follow analytically:
\begin{align}
  P(V) &= -\left(\frac{\partial F}{\partial V}\right)_T \label{eq:P_BM3} \\
    &= \frac{3B_0}{2}\left(\eta^{7}-\eta^{5}\right)
          \left[1+\frac{3}{4}\left(B_0'-4\right)\left(\eta^{2}-1\right)\right], \nonumber\\
  B_T(V) &= -V\left(\frac{\partial P}{\partial V}\right)_T .
  \label{eq:B_BM3}
\end{align}
Table~\ref{tab:hcp_300K} shows the resulting BM3 fitted parameters for hcp-Fe at $T=300$~K, with several experimental EOS references. Among them, we will use the values reported by Yamazaki \textit{et al.}~\cite{yamazaki2012p} as our main experimental reference, which provided isothermal $P$--$V$ measurements at the temperature conditions considered in our calculations.

We first examine the effect of electronic correlations by comparing DFT and DFT+GA results. As shown in Fig.~\ref{fig1}(a) and as tabulated in Table~\ref{tab:hcp_300K}, DFT predicts an equilibrium volume of $V_0^{\mathrm{DFT}}=10.19$\,\angs{}$^3$/atom, well below the experimental values indicated by the grey box. Including electronic correlations at the DFT+GA level increases the equilibrium volume to $V_0^{\mathrm{DFT+GA}}=10.97$\,\angs{}$^3$/atom, close to the experimental value of $V_0^{\mathrm{exp}} = 11.08(3)$\,\angs{}$^3$/atom~\cite{yamazaki2012p}. Electronic correlations also make the free energy curve noticeably flatter. The bulk modulus decreases from $B_0^{\mathrm{DFT}}=291$\,GPa to $B_0^{\mathrm{DFT+GA}}=224$\,GPa, approaching the experimental value of $B_0^{\mathrm{exp}} =202(7)$\,GPa. The pressure derivative $B_0'$ changes only slightly, from $4.58$ to $4.73$, and remains consistent with the experimental value of $4.5(2)$.

Since the experimental zero-pressure parameters are extrapolated from high-pressure measurements, we also compare the bulk modulus $B_T(P)$ at $P=20$\,GPa, within the stable pressure range of hcp-Fe.
Electronic correlations reduce from $380$\,GPa in DFT to $314$\,GPa in DFT+GA, approaching the experimental value of $288$\,GPa. Electronic correlations therefore substantially correct both the underestimated equilibrium volume and the excessive stiffness predicted by DFT.

\begin{figure*}[ht!]
    \centering
    \includegraphics[width=0.95\linewidth]{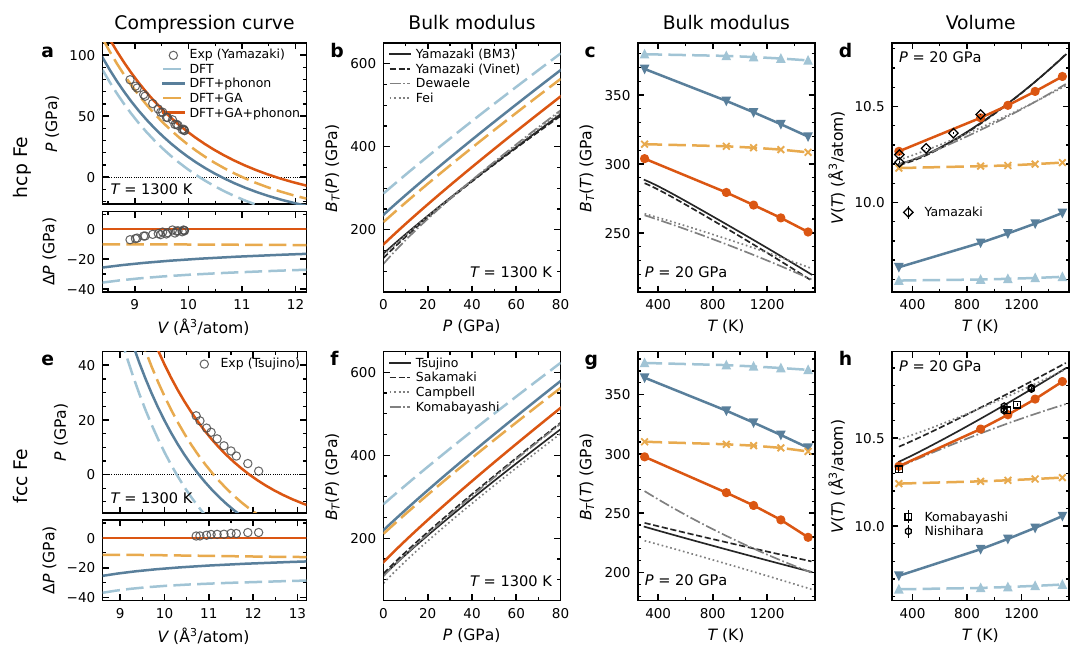}
    \caption{{\bf Equations of states of hcp-Fe and fcc-Fe at higher temperatures.} {\bf a, e.} Compression curve $P(V)$ at $T=1300$ K, obtained from DFT, DFT+phonon, DFT+GA, and DFT+GA+phonon. Open circles are experimental data from the references ~\cite{yamazaki2012p} for hcp-Fe at 1300 K and ~\cite{tsujino2013equation} for fcc-Fe at 1273 K. The lower panels show the pressure difference $\Delta P(V)$ defined in the caption of Figure~\ref{fig1}.  {\bf b, f.} Isothermal bulk modulus $B_T(P)$ at $T=1300$ K, compared with experimental equations of states. For hcp-Fe, Yamazaki~\cite{yamazaki2012p} with BM3 and Vinet forms, Dewaele~\cite{dewaele2006quasihydrostatic}, and Fei~\cite{fei2016thermal} are shown, and for fcc-Fe, Tsujino~\cite{tsujino2013equation}, Sakamaki~\cite{sakamaki2009melting}, Campbell~\cite{campbell2009high}, and Komabayashi~\cite{komabayashi2010internally} are shown. Temperature-dependent {\bf c, g.} isothermal bulk modulus $B_T(T)$ and {\bf d, h.} volume $V(T)$ at $P=20$~GPa.
    }
    \label{fig2}
\end{figure*}

At this temperature condition of $T=300$~K, phonon contribution to the free energy provides a small correction. As shown in the free energy curves in Figure~\ref{fig1}(a) and Table~\ref{tab:hcp_300K}, adding phonon contributions to DFT increases $V_0$ only to $10.28$\,\angs{}$^3$/atom and reduces $B_0$ to $280$ and $B_T(20\,\mathrm{GPa})$ to $369$\,GPa, still far from the experimental values.
When instead adding phonons to DFT+GA, we observe a further increase of $V_0$ to $11.10$\,\angs{}$^3$/atom into closer agreement, within the uncertainty of the reference values (grey box). We also observe a reduction of $B_0$ to $213$\,GPa and of $B_T(20\,\mathrm{GPa})$ to $304$\,GPa, a substantially better improvement.
Thus, electronic correlations account for most of the improvement over DFT at room temperature, while phonons provide only a smaller additional correction.

In Fig.~\ref{fig1}(b), we show the resulting compression curves, $P(V) = -(\tfrac{\partial F}{\partial V})_T$, with the inset showing the pressure difference $\Delta P(V)$ relative to DFT+GA+phonon.
Over the volume range shown, DFT gives pressures roughly $20$--$40$\,GPa smaller than the DFT+GA+phonon estimations. Including phonons at the DFT level changes the pressure by only a few GPa, as shown in the inset. 
As discussed in the introduction, the correction from the electronic correlations becomes significant at relatively low pressure conditions below $100$\,GPa, where DFT compression curve starts to deviate form the experimental results and DFT+GA shows a good agreement. Agreements in both $P(V)$ and $B_T$ (in Table~\ref{tab:hcp_300K}) indicates that DFT+GA correctly describes the slope and the concavity of the free-energy curve of hcp-Fe.

\section{hcp- and fcc-iron at higher temperatures}


We now extend the analysis to higher temperatures and examine both the hcp and fcc phases of iron.
Figures~\ref{fig2}(a,e) show the compression curves of hcp-Fe (top panels) and fcc-Fe (bottom) at $T=1300$\,K, compared with experimental measurements performed at $1300$\,K for hcp-Fe~\cite{yamazaki2012p} and $1273$~K for fcc-Fe~\cite{tsujino2013equation}. The bottom part of each panel shows  $\Delta P(V)$, the pressure differences between the calculations/experiments compared to the DFT+GA+phonon calculation. It highlights the separate contributions of electronic correlations and phonons to the pressure.
As was found for hcp-Fe at room temperature, in both phases, DFT underestimates the pressure $P(V)$. Including electronic correlation effects substantially increases the pressure and reduces the discrepancy with experiment (see lower panels). However, at these high temperature conditions, the phonon contributions to the free energy provide an additional pressure increase, bringing both compression curves eventually closer to the experimental observations. This phonon-induced pressure increase is more pronounced in fcc-Fe than in hcp-Fe. The same trends are found at $T = 900$, $1100$, and $1500$~K, as shown in the Supplemental Figure~\ref{supp:compression}.

The corresponding isothermal bulk moduli, $B_T(P)$, are shown in Figs.~\ref{fig2}(b,f). The results are compared with the experimental thermal EOSs for hcp-Fe~\cite{yamazaki2012p,dewaele2006quasihydrostatic,fei2016thermal} and fcc-Fe~\cite{tsujino2013equation,sakamaki2009melting,campbell2009high,komabayashi2010internally}. In both the hcp and fcc phases, a systematic improvement in quantitative agreement is shown: electronic correlations reduce the overestimation of the stiffness, and including the phonon contribution further decreases $B_T(P)$ toward the experimental EOS values. The pressure dependence remains broadly consistent, with the main improvement arising from the reduction in the overall stiffness. 

Figures~\ref{fig2}(c,g) and ~\ref{fig2}(d,h) then show the temperature dependence of the isothermal bulk moduli $B_T(T)$ and volumes $V(T)$ at $P=20$~GPa, respectively. Consistent with previous observations, including correlation effects leads to a quantitative improvement in both quantities by reducing $B_T$ and increasing $V$, however, the temperature dependence remains weak throughout the temperature range considered. Including phonon contribution to the free energy then produces a pronounced temperature-dependence in both $B_T(T)$ and $V(T)$ by accounting for thermal expansion and thermal softening, overall giving good agreement to the experiments. 

Considering correlation effects and phonon contributions together reproduces the volume and its temperature dependence accurately, yet there is residual mismatch in the bulk modulus where DFT+GA+phonon slightly overestimates. 
We note that the phonon free energy used here is calculated within DFT at quasi-harmonic level of approximation. Treating phonon contribution beyond the harmonic approximation, either by including anharmonic or correlation-induced electron-phonon effects~\cite{leonov2014electronic, han2018phonon}, could potentially resolve the residual discrepancy with the experiments. Increasing the number of ghosts $B$ beyond the GA limit can also provide another systematic route to refine the treatment of electronic correlations~\cite{giuli2026unifying}, which can capture more accurately the behavior of fluctuating local moments and the effect on the stiffness.

\section{FCC-HCP phase transition}

\begin{figure}
    \centering
    \includegraphics[width=0.9\linewidth]{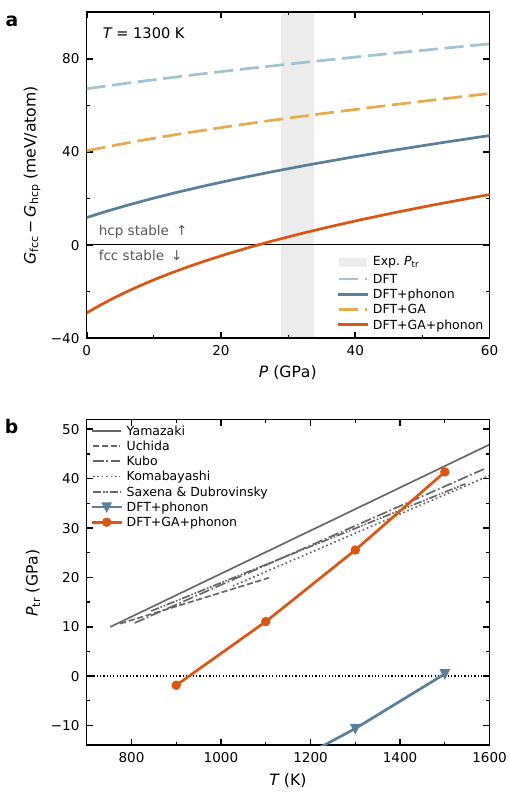}
    \caption{{\bf fcc--hcp transition of Fe.}
      {\bf a.} Gibbs free-energy difference $G_{\mathrm{fcc}}-G_{\mathrm{hcp}}$ at $T = 1300$~K from DFT, DFT+phonon, DFT+GA, and DFT+GA+phonon. Positive values mean hcp is stable.
      The grey box marks the experimental transition pressure at 1300~K, 28.9--33.8~GPa, taken from the experimental boundaries in {\bf b}.~\cite{yamazaki2012p, kubo2003situ, komabayashi2009situ,komabayashi2010internally, saxena2000iron}. DFT+GA+phonon gives $P_{\mathrm{tr}} = 25.5$~GPa.
      {\bf b.} Calculated fcc--hcp phase transition pressures $P_{\mathrm{tr}}(T)$ at $T=900$, 1100, 1300, and 1500~K from DFT+phonon (inverted triangle) and DFT+GA+phonon (circle), compared with experiments (grey lines)~\cite{yamazaki2012p, kubo2003situ, komabayashi2009situ, komabayashi2010internally, saxena2000iron, uchida2001stability}.
      }
    \label{fig3}
\end{figure}

In this section, we now compare the Gibbs free energy and the relative stability of the hcp and fcc structural phases. Gibbs free energy is given by
\begin{equation}
  G(P,T)=\min_V\left[F(V,T)+PV\right],
\end{equation}
and Figure~\ref{fig3}(a) shows the Gibbs free energy difference $\Delta G(P)$ between the two phases, defined by $\Delta G(P,T)=G_{\mathrm{fcc}}(P,T)-G_{\mathrm{hcp}}(P,T)$. The data were obtained at $T=1300$~K, where the Helmholtz free energy $F(V)$ used to calculate the Gibbs free energy is shown in the Supplemental Figure~\ref{supp:free}. 

In DFT, the fcc phase is less stable than the hcp phase for the entire pressure range calculated in this work. Including electronic correlations with DFT+GA, we find that the fcc phase becomes more favored, yet the hcp phase remains the most stable phase. The contribution of phonon free-energy also stabilizes the fcc phase relative to the hcp phase, as shown in the DFT+phonon curve. However, it is not yet sufficient to stabilize the fcc phase, giving a negative transition pressure of $-10.6$~GPa (see Figure~\ref{fig3}(b)). When both electronic correlations and phonon contributions are included, $\Delta G$ becomes negative at low pressures. Therefore, DFT+GA+phonon yields a transition pressure from fcc to hcp of $P_{\mathrm{tr}}^{\mathrm{DFT+GA+phonon}}=25.5$~GPa, close to the experimental range of 28.9--33.8~GPa indicated by the vertical grey box in Fig.~\ref{fig3}(a).

In Fig.~\ref{fig3}(b), we show the resulting fcc--hcp phase boundary as a function of temperature, compared to experimental reference boundaries~\cite{yamazaki2012p,kubo2003situ,komabayashi2009situ,komabayashi2010internally,saxena2000iron}. The DFT+GA+phonon calculation well-reproduces the transition pressure $P_{\rm tr}$ at relatively high temperatures around $1300$--$1500$~K. While DFT+phonon predicts $P_{\rm tr}$ to be 0.45~GPa and -10.6~GPa at $T=1500$~K and $1300$~K, respectively, DFT+GA + phonon predicts $P_{\rm tr}$ to be $41.36$~GPa and $25.54$~GPa, close to experiments. However, as the temperature is reduced, DFT+GA+phonon shows increasingly larger deviations from the experimental values. This comes from the fact that the overall slope $dP_{\rm tr}/dT$ of the fcc--hcp phase transition boundary is roughly twice that in the experiment. The slope $dP_{\rm tr}/dT$ at $T=1300$~K obtained from the DFT+GA+phonon calculation and the experiments are tabulated in Table~\ref{tab:dPdT}. The ratio of $dP_{\rm tr}/dT$ between the calculation and the experiments is between $1.74$--$2.06$. 

Through the Clausius–Clapeyron equation $dP/dT = \Delta S / \Delta V$, one can decompose the difference in $dP_{\rm tr}/dT$ into the differences in $\Delta V=V_{\rm fcc} - V_{\rm hcp}$ and $\Delta S = S_{\rm fcc} - S_{\rm hcp}$. $\Delta V$ and $\Delta S$ were directly extracted from the BM3 fitted EOS, the compression curves, and the free energies at the transition pressure. Table~\ref{tab:dPdT} clearly shows that the overestimation in $dP_{\rm tr}/dT$ is mainly attributed to the overestimation in the entropy difference between the two phases. Extracting the entropy differences from the electronic part of the free energy $F_{\rm el}$ and the vibrational part $F_{\rm vib}$ separately gives $\Delta S_{\rm el} = 0.205$ $(k_B/{\rm Fe})$ and $\Delta S_{\rm vib} = 0.502$ $(k_B/{\rm Fe})$. Similarly to the discussions in the previous section, this suggests that a more accurate description of lattice vibrations, going beyond the quasi-harmonic approximation by including anharmonic effects or including the effects of electron correlations on electron--phonon coupling, may be needed~\cite{leonov2011electronic,han2018phonon,coulter2026electron, abramovitch2025electron}. Extending the DFT+GA+phonon calculation to the ghost-GA ($B>1$) may also improve the discrepancies in the total entropy difference coming from the electronic part.

{\renewcommand{\arraystretch}{1.5}
\begin{table}[t!]
    \centering
    \caption{
    {\bf Electronic and vibration contribution to the temperature-dependence of the transition pressure at $T=1300$~K.}  The slope of the transition pressure with respect to the temperature, $dP_{\rm tr}/dT$, the difference in the entropy and the transition volume between the fcc and hcp phases, $\Delta S = S_{\rm fcc} - S_{\rm hcp}$ and $\Delta V = V_{\rm fcc} - V_{\rm hcp}$, respectively. Experimental values are extracted from the reported phase transition lines and the EOSs discussed in the text. 
    \vspace{0.5em}
    }
    \label{tab:dPdT}
    \small
    \begin{ruledtabular}
    \begin{tabular}{lccc}
    & \shortstack{$dP_{\rm tr}/dT$\\ (GPa/K)}
    & \shortstack{$\Delta V$\\ (\angs{}$^3$)}
    & \shortstack{$\Delta S$\\ ($k_B$)} \\
    \hline
    DFT+GA+phonon   &  0.07574    & 0.1287        & 0.706     \\
    Exps~\cite{yamazaki2012p, komabayashi2010internally, tsujino2013equation, saxena2000iron, kubo2003situ}   & 0.0367--0.0436     & 0.098--0.117        & 0.3--0.329     \\
    \end{tabular}
    \end{ruledtabular}
\end{table}
}

\vspace{\baselineskip}
\section{Conclusion}

In this work, we have presented finite-temperature the combination of DFT and the GA as a computationally efficient approach for incorporating electronic correlations in predictions of the thermal equations of state and phase stability of elemental iron. 
In charge-self-consistent calculations including quasi-harmonic phonon contributions, at room temperatures, electronic correlations substantially improve the equations of state of hcp-iron by increasing the equilibrium volume and reducing the excessive stiffness predicted by DFT. 
At higher temperatures, in addition to correlation effects, phonon contributions becomes increasingly important, accounting for thermal expansion and thermal softening in both the hcp and fcc phases of iron. 
While DFT with phonon contributions still strongly underestimates the fcc--hcp transition pressure, including electronic correlations stabilizes fcc-Fe relative to hcp-Fe and brings the predicted transition pressure at higher temperatures closer to the experimental values. 
Despite the significant improvement in agreement with the experiment, the remaining quantitative discrepancies motivate further extensions, including anharmonic phonon calculations, extending GA calculations to ghost-GA ($B=3$), and a treatment of electron--phonon coupling with electronic correlations.

\section*{Acknowledgments}

RMW thanks support by the Gordon and Betty Moore Foundation,
Award GBMF12801 (\url{doi.org/10.37807/GBMF12801}).
JJ and YS thank support by NSFC (T2422016). The Flatiron Institute is a division of the Simons Foundation.
\newline


\bibliographystyle{apsrev4-2}
\bibliography{reference}

\newpage
\begin{widetext}
    
\appendix
\section*{APPENDIX}

\renewcommand{\thefigure}{S\arabic{figure}} 
\setcounter{figure}{0}                      

\section{Compression Curves of FCC and HCP Iron at High Temperatures\label{app:a}}

\begin{figure}[h]
    \centering
    \includegraphics[width=0.9\linewidth]{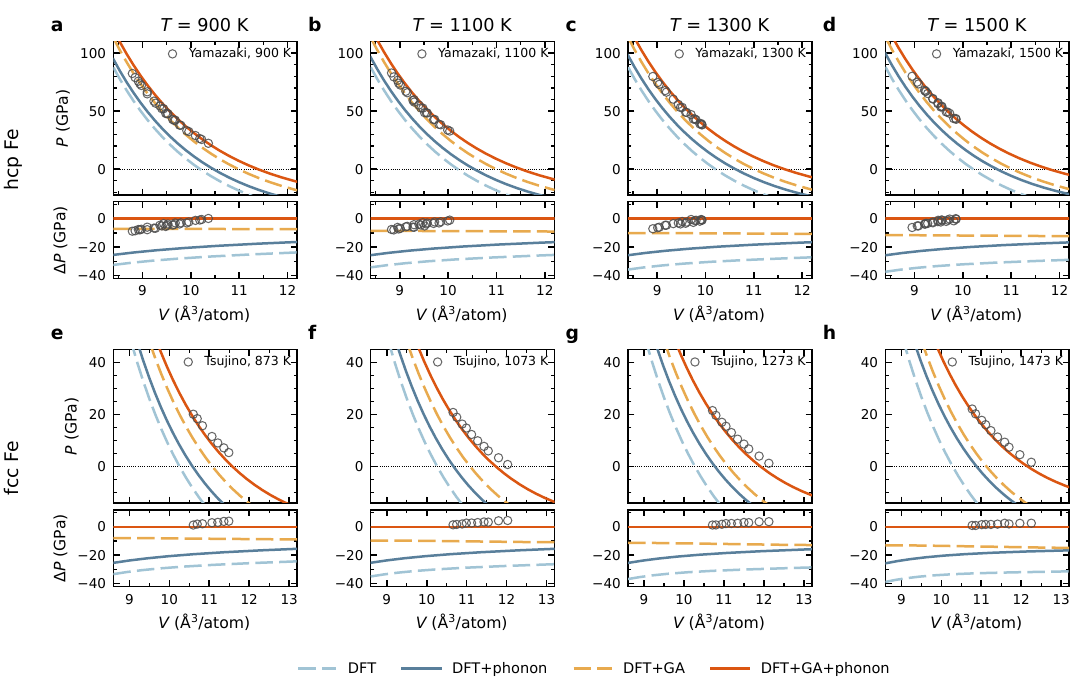}
    \caption{Compression curves $P(V)$ of hcp ({\bf a--d})and fcc-Fe ({\bf e--h}) at $T = 900$, 1100, 1300 and 1500~K,
  obtained from BM3 fits of DFT, DFT+phonon, DFT+GA, and DFT+GA+phonon free energies.
  Open circles are experimental data for hcp Fe at 900, 1100, 1300, and 1500~K~\cite{yamazaki2012p} and for fcc Fe at 873, 1073, 1273, and 1473~K~\cite{tsujino2013equation}.
  The lower panels show $\Delta P(V) = P_X(V) - P_{\mathrm{DFT+GA+phonon}}(V)$, where $X$ denotes
  DFT, DFT+phonon, DFT+GA, or experiment, and the solid line marks DFT+GA+phonon.}
    \label{supp:compression}
\end{figure}

\newpage
\section{Helmholtz free energy of hcp-\NoCaseChange{-Fe} and fcc-\NoCaseChange{-Fe} }

\begin{figure}[h]
    \centering
    \includegraphics[width=0.9\linewidth]{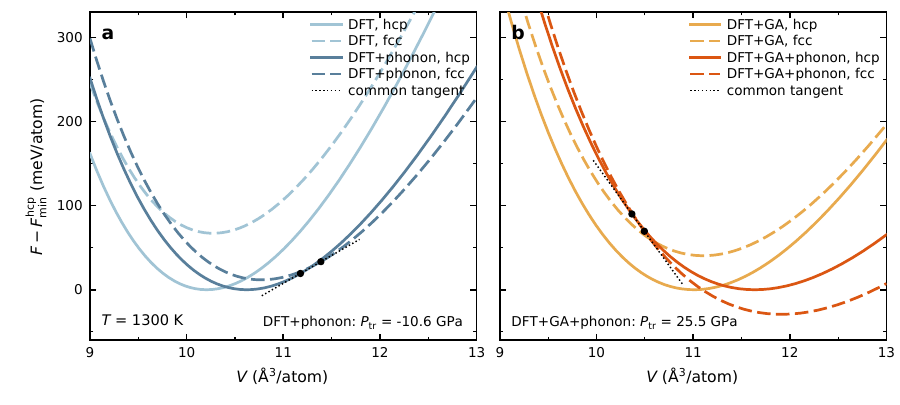}
    \caption{
    Helmholtz free energy curves $F(V)$ of hcp-Fe (solid line) and fcc-Fe (dashed line) at $T=1300$~K, obtained from BM3 fits of ({\bf a}) DFT, DFT+phonon, ({\bf b}) DFT+GA, and DFT+GA+phonon calculations. 
    Black short-dashed line and circles mark the common tangent line for fcc--hcp phase transition, with the estimated transition pressure $P_{\rm tr}$ written as the inset text.
    }
    \label{supp:free}
\end{figure}

\end{widetext}

\end{document}